%% file: main.tex
\documentclass[11pt]{article}
\usepackage[T1]{fontenc}
\usepackage{lmodern}
\usepackage[margin=1in]{geometry}
\usepackage{amsmath,amssymb,amsthm}
\usepackage{graphicx}
\usepackage{booktabs}
\usepackage{listings}
\usepackage{xcolor}
\usepackage{algorithm}
\usepackage{algpseudocode}
\usepackage[numbers,sort&compress]{natbib}
\usepackage[colorlinks=true,linkcolor=blue!50!black,citecolor=blue!50!black,urlcolor=blue!50!black]{hyperref}
\usepackage{url}
\usepackage[section]{placeins}

\newtheorem{lemma}{Lemma}

\theoremstyle{remark}

\lstdefinestyle{pas}{language=Pascal,basicstyle=\ttfamily\footnotesize,keywordstyle=\bfseries,
  columns=fullflexible,keepspaces=true,numbers=left,numberstyle=\tiny\color{gray},frame=single,
  framerule=0.3pt,breaklines=true,rulecolor=\color{gray!60},xleftmargin=1.5em,morekeywords={inc,dec}}

\newcommand{\Ap}{PPS}

\title{Prefix Pivot Sort: Quicksort with a Sorted-Prefix Pivot,\\
from a 2007 Student Idea to an Adaptive General-Purpose Sort}
\author{Meysam Khadiviboroujeni\\[2pt]
\normalsize Independent researcher\\
\normalsize\texttt{meysam.khadivi@yahoo.com}, \texttt{khadivi.me@gmail.com}}
\date{December 2026}

\begin{document}
\maketitle

\begin{abstract}
We describe Prefix Pivot Sort (PPS), an in-place, unstable comparison sort that grew out of a quicksort variant written by the author in 2007. The original idea has three parts: use the last (largest) element of the longest non-decreasing prefix of the range as the pivot, so the prefix is never partitioned; pass the end of the still-intact prefix to the left recursive call as a \emph{header} hint, so it is never scanned again; and use the first descent after the prefix as a sentinel, so the right-to-left scan needs no bounds check. Each ingredient is related to known techniques, including the sorted-part pivots of Proportion Extend Sort and Symmetry Partition Sort, but we have not found this combination published. The 2007 version sorts sorted input with $n-1$ comparisons, but it uses more comparisons than classic quicksort on random input and quadratic on some simple patterns. We show how the idea became a robust general-purpose sort: a four-sample test that decides when the prefix pivot is useful, a mirrored sorted-suffix pivot, a Timsort-style run scan with galloping merges, branchless block and Lomuto partitions, equal-key handling, sorting networks, and a heap-sort fallback. Implementations in C++, Rust, Go and Pascal were tested on more than a million arrays, with sanitizers and Miri. On one machine, over 11 input patterns, 4 element types and sizes up to $10^6$, PPS is $1.22\times$ (gcc) to $1.44\times$ (clang) faster than pdqsort on random data and $2.8$--$3.1\times$ faster on structured data in C++, and $1.76\times$ and $2.46\times$ faster than Go's \texttt{slices.Sort}. In Rust it is $3.03\times$ faster than \texttt{sort\_unstable} on structured data but $1.22\times$ slower on random data. These results come from a single cloud machine and need independent confirmation.
\end{abstract}

\section{Introduction}

Quicksort~\cite{hoare1962} remains the basis of most general-purpose unstable sorting routines. Over six decades its engineering has absorbed many refinements: median-of-three and ninther pivots~\cite{sedgewick1978,bentley1993}, introspective fallback to heap sort~\cite{musser1997}, branch-free partitioning~\cite{edelkamp2019}, and pattern detection~\cite{peters2021,ipnsort2024}. A parallel line of work on \emph{adaptive} sorting~\cite{mannila1985,estivill1992} studies algorithms whose cost decreases with the amount of existing order in the input; in practice this is represented by Timsort~\cite{timpeters2002} and its successors~\cite{munro2018}.

This paper records the history and the present form of a quicksort variant that sits between these two lines. In September 2007, as a student, the author wrote a Delphi quicksort (Listing~\ref{lst:2007}) whose pivot is the last element of the sorted prefix of the range. The prefix is not partitioned again, its end is passed to the left recursion as a \emph{header} hint, and the first descent after it serves as a sentinel. In December 2026 this code was reviewed, analysed, and developed through five versions into a complete adaptive sort, with implementations in four languages.

\paragraph{Contributions.}
\begin{itemize}
\item We state the original 2007 algorithm, prove the two invariants it depends on (the sentinel and the intact prefix), and measure its behaviour, including its failure modes (Section~\ref{sec:orig}).
\item We discuss its relation to prior work. The closest relatives are Chen's Proportion Extend Sort~\cite{chen2001} and Symmetry Partition Sort~\cite{chen2008}, which take the \emph{median} of a sorted part as the pivot (Section~\ref{sec:related}).
\item We describe the final algorithm (Section~\ref{sec:final}), in particular how the sorted-prefix pivot is made safe: a four-sample usefulness test, a mirrored sorted-suffix pivot, and an interaction with a run-detecting merge layer and modern branchless partitions.
\item We report correctness testing and a cross-language benchmark with identical inputs in C++, Rust, Go and Pascal (Sections~\ref{sec:impl} and~\ref{sec:eval}), and discuss the limitations of this evidence (Section~\ref{sec:discussion}).
\end{itemize}

We do not claim a new complexity result. The contribution is a practical one: a simple observation from 2007 that turns out to combine well with present-day sorting engineering.

\section{Background and related work}\label{sec:related}

\paragraph{Pivots and sentinels.} Hoare's original partition~\cite{hoare1962} and Sedgewick's analysis~\cite{sedgewick1978} established the inner loops still used today. Sedgewick showed that the partition scans can run without bounds checks if a sentinel value is present at the ends of the range; median-of-three pivot selection provides such sentinels for free. Bentley and McIlroy~\cite{bentley1993} added the ninther (median of three medians) for large arrays and three-way partitioning for equal keys. McIlroy~\cite{mcilroy1999} showed that any quicksort with a deterministic pivot rule can be driven to quadratic time by an adversarial comparison function. Musser's introsort~\cite{musser1997} bounds the worst case by switching to heap sort after too many levels of recursion.

\paragraph{Pattern-defeating quicksort and successors.} Peters' pdqsort~\cite{peters2021} combines introsort with the block partition of Edelkamp and Wei{\ss}~\cite{edelkamp2019} (which avoids branch mispredictions), an ``already partitioned'' check followed by a bounded insertion sort, equal-key detection by comparing the pivot with the element before the range, and pattern breaking after unbalanced partitions. pdqsort is the unstable sort of Go's standard library since Go~1.19~\cite{go119}. Bergdoll and Peters' ipnsort~\cite{ipnsort2024}, the implementation of Rust's \texttt{sort\_unstable} since Rust~1.81~\cite{rust181}, adds a branchless Lomuto partition with a cyclic permutation, sorting networks~\cite{dobbelaere} and a bidirectional merge in the small sort~\cite{quadsort}, and detection of a fully sorted or reversed input.

\paragraph{Adaptive sorting.} Measures of presortedness and optimal adaptive algorithms are surveyed in~\cite{mannila1985,estivill1992}. Cook and Kim~\cite{cook1980} compared sorting algorithms on nearly sorted lists: straight insertion sort was best for short or very nearly sorted lists, a quicksort variant otherwise, and a combination of the two with merging did at least as well as either. Timsort~\cite{timpeters2002} detects natural runs, reverses strictly descending ones, and merges runs with a galloping merge; its worst-case behaviour was analysed in~\cite{auger2018}, and Munro and Wild~\cite{munro2018} gave merge policies that adapt optimally to run lengths.

\paragraph{Sorted parts as pivot sources.} The closest work we know is by Chen. Proportion Extend Sort (PEsort)~\cite{chen2001} keeps a sorted part $S$ and an unsorted part $U$ whose size is kept at most a fixed multiple of $|S|$. It uses the \emph{median} of $S$ as the pivot, partitions $U$ around it, and recursively grows $S$. Symmetry Partition Sort~\cite{chen2008} refines this by allowing the sorted and unsorted parts in either order and by using the sorted items at both ends of the block being partitioned as sentinels. Both algorithms use the sorted part as a source of good (median) pivots. \Ap{} instead uses the \emph{maximum} of a \emph{natural} sorted prefix found by a scan of the input. This choice keeps the whole prefix on the left side of the pivot, so the prefix never has to be moved or rescanned. On random data it is a poor pivot; on presorted data it makes the sorted part free. The final algorithm also uses the symmetric idea at the end of the range.

To the best of our knowledge, the combination ``pivot = last element of the natural ascending prefix, plus a header hint that lets the left recursion skip that prefix'' has not been published. Each of its ingredients, however, is related to known ideas: sortedness checks appear in pdqsort and ipnsort, sorted-part pivots in PEsort, and sentinels in Sedgewick's work. The novelty is therefore modest.

\section{The original algorithm (2007)}\label{sec:orig}

Listing~\ref{lst:2007} is the clean version of the routine, unchanged from the file dated 30~September~2007. In that code the algorithm is called \textsc{Apadana} (the test program calls it \textsc{Sahar}); we keep the original identifiers in the listing and use the descriptive name Prefix Pivot Sort elsewhere. The test program it was written for (dated 28~September~2007) also counted comparisons and swaps and compared them with a first-element quicksort.

\begin{lstlisting}[style=pas,float=t,caption={The original 2007 Delphi code (procedure \texttt{Change} swaps two elements).},label=lst:2007]
procedure ApadanaSort(var list:array of integer; const min: integer; const max: integer);
begin
  if (min < max) then
    Apadana(list, min, max, min);
end;

procedure Apadana(var list: array of integer; const min: integer; const max: integer; const header: integer);
var
  p, num, i, j: integer;
begin
  if (header < min) then
    p := min
  else
    p := header;
  while (p < max) and (list[p] <= list[p + 1]) do
    inc(p);
  if (p < max) then
  begin
    i := p; j := max + 1; num := list[i];
    repeat
      repeat inc(i); until (i > max) or (num < list[i]);
      repeat dec(j); until (num > list[j]);
      if (i < j) then Change(list, i, j);
    until (i > j);
    change(list, p, j);
    if (min < j - 1) then Apadana(list, min, j - 1, p - 1);
    if (j + 1 < max) then Apadana(list, j + 1, max, j + 1);
  end;
end;
\end{lstlisting}

A call $\textsc{Apadana}(A, \mathit{min}, \mathit{max}, h)$ sorts $A[\mathit{min}..\mathit{max}]$ under the precondition that $A[\mathit{min}..h]$ is already non-decreasing (when $h<\mathit{min}$ nothing is known). It proceeds as follows:
\begin{enumerate}
\item \emph{Prefix scan.} Starting from $p=\max(h,\mathit{min})$, advance $p$ while $A[p]\le A[p+1]$. If $p$ reaches $\mathit{max}$, the range is sorted and the call returns after $\mathit{max}-p_0$ comparisons.
\item \emph{Prefix pivot.} Otherwise $A[\mathit{min}..p]$ is the longest non-decreasing prefix and $A[p+1]<A[p]$. The pivot is $v=A[p]$, the largest element of the prefix. Only $A[p+1..\mathit{max}]$ is partitioned, with Hoare-style scans; the pivot is finally swapped into its place $j$.
\item \emph{Recursion with header.} The left part $A[\mathit{min}..j-1]$ is sorted with header $p-1$; the right part with no header information.
\end{enumerate}

\begin{lemma}[Sentinel]\label{lem:sentinel}
In step 2 the right-to-left scan (\texttt{repeat dec(j) until num > list[j]}) never moves below index $p+1$. Hence it needs no bounds check, and at the end $p<j$.
\end{lemma}
\begin{proof}
We show that before each right-to-left scan there is an index $k$ with $p+1\le k<j$ and $A[k]<v$; the scan stops at the largest such $k$ or above it. Before the first scan, $j=\mathit{max}+1>p+1$ and $k=p+1$ works, because $A[p+1]<A[p]=v$. When a swap of $A[i]$ and $A[j]$ is made ($i<j$), the value moved to position $i$ is smaller than $v$, and $i\ge p+1$ because the left-to-right scan starts at $p$ and increments before its first test. The next right-to-left scan starts at $j-1\ge i$, so $k=i$ works. The scan therefore always stops at some index $\ge p+1$, and the final $j$ satisfies $j\ge p+1$.
\end{proof}

\begin{lemma}[Intact prefix]\label{lem:prefix}
After the partition, $A[\mathit{min}..p-1]$ is unchanged and therefore still non-decreasing, and every element of $A[\mathit{min}..j-1]$ is at most $v$. Passing header $p-1$ to the left call satisfies its precondition.
\end{lemma}
\begin{proof}
Both scans and all swaps touch only indices $\ge p$ (the left-to-right scan starts above $p$, and by Lemma~\ref{lem:sentinel} the right-to-left scan stays above $p$). The final swap writes $A[j]$ (a value $<v$) to position $p$. The prefix $A[\mathit{min}..p-1]$ is thus untouched. Its elements are $\le v$, being part of the non-decreasing prefix that ends in $v$.
\end{proof}

In the left call the scan resumes at $p-1$, so the $p-\mathit{min}$ comparisons of the old prefix are not repeated. On a sorted input the algorithm performs exactly $n-1$ comparisons and no swaps. An input consisting of a long sorted prefix followed by a short unsorted tail is handled by partitioning only the tail around the prefix maximum.

\paragraph{Behaviour on random data.} For a random permutation the probability that the first $k$ elements are increasing is $1/k!$, so the expected prefix length is $\sum_{k\ge1}1/k! = e-1\approx 1.72$. The pivot is thus the maximum of about two random elements, which is biased towards large values. Splits are less balanced than with a random pivot, and the comparison count rises (Table~\ref{tab:orig}): about $1.37$--$1.43\,n\log_2 n$, against $1.21$--$1.24\,n\log_2 n$ for the same loops with a first-element pivot and $1.15$--$1.16\,n\log_2 n$ with median-of-three.

\paragraph{Failure modes.} The 2007 version has no defence against bad splits. A reversed input yields a prefix of length one and a pivot that is the maximum, so it is quadratic (though with about half the comparisons of first-element quicksort, as the test program of 2007 already showed). A more instructive failure is a sorted array whose last 5\% is replaced by random values. The prefix maximum is larger than almost all of the tail. Each level therefore splits off only the pivot, and the next level uses the next prefix element as its pivot, which is again larger than the tail. The result is $\Theta(n\cdot t)$ work for a tail of length $t$ (Table~\ref{tab:orig}, $1133\,n\log_2 n$ comparisons at $n=10^6$). The prefix pivot is excellent when the prefix maximum actually separates the remaining elements, and harmful when it does not. Most of the later design is about telling these two cases apart cheaply.

\begin{table}[htbp]
\centering\small
\caption{Comparisons, in units of $n\log_2 n$, of the 2007 algorithm and of the same partition loops with a first-element pivot and with a median-of-three pivot (mean over 3--50 arrays). ``--'' = not run (quadratic).}\label{tab:orig}
\begin{tabular}{lrrrr}\toprule
Pattern & $n$ & 2007 version & first element & median of 3\\\midrule
random & $10^4$ & 1.37 & 1.21 & 1.15\\
random & $10^6$ & 1.43 & 1.24 & 1.16\\
random, $n/10$ distinct values & $10^6$ & 1.41 & 1.40 & 1.29\\
sorted & $10^4$ & 0.075 & 376 & 0.99\\
sorted & $10^6$ & 0.050 & -- & 0.98\\
nearly sorted (1\% swaps) & $10^4$ & 0.64 & 27.0 & 1.00\\
nearly sorted (1\% swaps) & $10^6$ & 0.91 & -- & 1.00\\
sorted + 5\% random tail & $10^4$ & 17.2 & 11.4 & 1.35\\
sorted + 5\% random tail & $10^6$ & 1133 & -- & 1.85\\
reversed & $10^4$ & 188 & 376 & 0.99\\\bottomrule
\end{tabular}
\end{table}

\section{From the 2007 idea to the final algorithm}\label{sec:evolution}

The development in December 2026 went through five versions, each measured against pdqsort, \texttt{std::sort} and Timsort before the next step. Table~\ref{tab:versions} summarises it. Two observations guided the process. First, the prefix scan is almost free on random data (the expected prefix is short), so the prefix idea can stay in every recursive call. Second, profiling showed that after version~3 the remaining gap to pdqsort on random data came entirely from the partition loop (a branchy Hoare tail after the block partition), not from the prefix logic.

\begin{table}[htbp]
\centering\small
\caption{Versions of Prefix Pivot Sort.}\label{tab:versions}
\begin{tabular}{p{1.4cm}p{8.6cm}p{4.6cm}}\toprule
Version & Added & Effect (C++ unless noted)\\\midrule
2007 & prefix pivot, header hint, sentinel scan & $n-1$ comparisons on sorted input; quadratic on reversed and other patterns\\
2 & prefix pivot only if the prefix covers $\ge n/4$; reversal of descending ranges; ninther pivot otherwise; insertion sort for $n\le 24$; heap sort after $\log_2 n$ bad splits & matches branchy pdqsort; 2--3$\times$ fewer comparisons on sorted/reversed\\
3 & branchless block partition when the ninther samples show disorder; equal-key partition; pattern breaking; bounded insertion sort & random $10^7$: 550\,ms (v2: 1050\,ms)\\
4 & top-level run scan with galloping merges (Timsort ideas, no stability); sorted-suffix (\emph{trailer}) pivot & $\sim$10$\times$ faster on multi-run patterns; random 2--5\% slower\\
5 & full pdqsort-style branchless partition; unguarded insertion sort; optional radix path for 32-bit integers & random int32 equal to pdqsort\\
final & four-sample gate for prefix/suffix pivots; non-strict descending runs; branchless Lomuto with cyclic permutation and sorting networks for small types; move semantics, safe ports & see Section~\ref{sec:eval}\\\bottomrule
\end{tabular}
\end{table}

A review of version~5 before the final version found two performance problems and three robustness problems. On the performance side, descending runs with equal keys (e.g.\ $9,9,8,8,7,7,\dots$) were not detected, making that pattern $6.5\times$ slower than pdqsort; and the prefix pivot was taken even when a sample showed that it would split off almost nothing. On the robustness side, the C++ code used \texttt{long} indices, which overflow for $n>8.4\cdot10^6$ on 64-bit Windows (an out-of-bounds read in a sampling routine); the Rust port could double-free an element if the comparison function panicked; and unguarded loops in the Go and Rust ports could index out of bounds when given an inconsistent comparison function. All of these are fixed in the final version.

\section{The final algorithm}\label{sec:final}

Algorithm~\ref{alg:top} shows the top level and Algorithm~\ref{alg:core} the quicksort core. Both are simplified; the C++ header is about 600 lines.

\begin{algorithm}[htbp]
\caption{Top level}\label{alg:top}
\begin{algorithmic}[1]
\Procedure{Sort}{$A[0..n)$}
\If{$n<64$} \State \Call{Core}{$A$, $0$, $n-1$, header $=0$}; \Return \EndIf
\State Scan natural runs: non-decreasing, or non-increasing (equal keys allowed); reverse non-increasing runs of length $\ge 32$.
\State Inside unsorted stretches, test windows of 16 elements without branches.
\If{unsorted total $>n/4$ \textbf{or} number of blocks $>\mathrm{clamp}(n/128,4,256)$}
  \State \Call{Core}{$A$, $0$, $n-1$, header $=$ end of the first ascending run}; \Return
\EndIf
\State Sort each unsorted block with \Call{Core}{}.
\State Repeatedly merge the adjacent pair with the smallest total size (galloping merge, buffer $\le n/2$).
\EndProcedure
\end{algorithmic}
\end{algorithm}

\begin{algorithm}[htbp]
\caption{Core (one iteration; the smaller side is recursed on, the larger side is looped on)}\label{alg:core}
\begin{algorithmic}[1]
\Procedure{Core}{$A$, $\mathit{mn}$, $\mathit{mx}$, header $h$, trailer $t$, budget}
\If{$n=\mathit{mx}-\mathit{mn}+1\le 24$ (32 for small types)} \State small sort (networks + insertion sort); \Return \EndIf
\State $p\gets$ end of the non-decreasing prefix, scanning from $\max(h,\mathit{mn})$ \Comment{2007 idea}
\If{$p=\mathit{mx}$} \Return \EndIf
\If{the range is non-increasing} \State reverse it; \Return \EndIf
\If{$p-\mathit{mn}\ge n/4$ \textbf{and} one of 4 samples of $A[p+1..\mathit{mx}]$ is $>A[p]$}
  \State partition $A[p+1..\mathit{mx}]$ around $A[p]$: original 2007 loop if the 4 samples are in order, block partition otherwise
  \State recurse with header $p-1$ on the left part \Comment{Lemma~\ref{lem:prefix}}
\ElsIf{the sorted suffix $A[q..\mathit{mx}]$ covers $\ge n/4$ \textbf{and} a sample of $A[\mathit{mn}..q)$ is $<A[q]$}
  \State mirror image: pivot $A[q]$, partition only $A[\mathit{mn}..q)$, keep the trailer \Comment{trailer}
\Else
  \State ninther pivot; $d\gets$ number of swaps needed to sort the 9 samples (``disorder'')
  \If{pivot $=$ element before the range} \State put all keys equal to the pivot left; continue with the rest \EndIf
  \State $d=0$: branchy Hoare partition; small $d$: block partition; large $d$ and small type: branchless Lomuto
  \If{the split is worse than $1/8$} \State budget$\,\gets\,$budget$-1$; if budget $=0$, heap sort and return; else shuffle 4 elements \EndIf
  \If{nothing was moved} \State try bounded insertion sort on both sides \EndIf
\EndIf
\EndProcedure
\end{algorithmic}
\end{algorithm}

\paragraph{The four-sample gate.} The failure modes in Section~\ref{sec:orig} occur when the prefix maximum is larger than almost everything that follows. The final version takes the prefix pivot only if the prefix covers at least a quarter of the range, and only if at least one of four equally spaced samples from the rest is larger than the pivot. Otherwise the step is skipped and the ninther path is taken. If the four samples are themselves in order, the rest is probably nearly sorted, and the original 2007 partition loop is used: it is branchy but well predicted, and it makes few swaps. Otherwise the branchless block partition is used. If a prefix split peels off less than $1/8$ of the rest, the prefix pivot is disabled for that subproblem.

\paragraph{The trailer.} The sorted suffix is the mirror image of the prefix: its first (smallest) element is used as the pivot, only the part before it is partitioned, and the known sorted suffix is passed on so that it is not rescanned. The suffix scan is skipped in subproblems whose enclosing range already showed disorder.

\paragraph{Choice of partition.} The ninther samples give a cheap disorder estimate. Zero swaps (samples in order) selects a branchy Hoare partition, which is fast when its branches are predictable. A few swaps selects the block partition of BlockQuicksort/pdqsort~\cite{edelkamp2019,peters2021}, which keeps nearly sorted data nearly sorted. Many swaps, for small types (trivially copyable, at most 16 bytes), selects the branchless cyclic Lomuto partition of ipnsort~\cite{ipnsort2024}, after a second check of local order (descents among 16 adjacent pairs) and only for ranges smaller than 2\,MB. Lomuto rewrites every element, and on larger ranges with few distinct values it was up to $1.4\times$ slower.

\paragraph{Guarantees.} The sort is unstable. The recursion is always on the smaller side, so the stack depth is $O(\log n)$. Extra memory is zero for inputs without usable runs and at most $n/2$ elements for merges. On non-decreasing or non-increasing inputs the algorithm runs in $O(n)$. For the ninther path, the bad-split budget of $\lceil\log_2 n\rceil$ and the heap-sort fallback give the usual $O(n\log n)$ introsort bound~\cite{musser1997,peters2021}. The prefix and suffix paths do not consume this budget; they are guarded by the size threshold, the sample test and the ``peeled off too little'' switch. We do not yet have a formal proof that these guards preserve the $O(n\log n)$ worst case, and we report adversarial experiments instead (Section~\ref{sec:robust}). A proof, or a simple modification that makes one easy (for example, charging unproductive prefix splits to the same budget), is left for future work.

\section{Implementations and testing}\label{sec:impl}\label{sec:robust}

The final algorithm exists in four implementations with the same structure: a single C++17 header \texttt{prefix\_pivot\_sort.hpp} (\texttt{prefix\_pivot::sort}, with an optional radix path for integers up to 32 bits), the Rust crate \texttt{prefix-pivot-sort}, the Go module \nolinkurl{github.com/meysam-khadivi/prefix-pivot-sort/go} (generated from one template for ordered types and for a less-function), and the Pascal unit \texttt{PrefixPivotSortUnit} for Delphi and Free Pascal. All four are released under the MIT or Apache-2.0 licence (at the user's choice) at \url{https://github.com/meysam-khadivi/prefix-pivot-sort}. The Pascal unit is the direct descendant of the 2007 code and omits the Lomuto partition and the sorting networks. The C++ version uses move semantics and works with move-only types and types without a default constructor. In Rust and Go every loop is guarded, so an inconsistent comparison function (including \texttt{<} on floating-point values with NaNs) can produce an unspecified order but never an out-of-bounds access, a lost element, or a panic. The Rust version uses drop guards so that a panicking comparison function leaves every element exactly once in the slice.

\paragraph{Correctness tests.} All implementations were checked against a reference sort on random arrays drawn from 16 patterns: more than 300{,}000 arrays per compiler in C++ (gcc and clang), 90{,}000 under AddressSanitizer and UBSan, element types including 32-byte structs (payload checked), long strings, \texttt{unique\_ptr} and doubles with NaN; 300{,}000 arrays in Rust release and 20{,}000 in debug builds, panics injected at random comparisons, four kinds of inconsistent comparison functions, and the Miri interpreter~\cite{miri} for undefined behaviour; 500{,}000 arrays in Go, including five inconsistent comparison functions on 60{,}000 arrays; and 300{,}000 arrays in Free Pascal with range and overflow checks enabled. No errors were found.

\paragraph{Adversarial inputs.} With McIlroy's adversary~\cite{mcilroy1999}, which decides comparison results lazily so as to harm the pivot choice, the final version used only $0.05$--$0.1\,n\log_2 n$ comparisons: the run scan recognises the structure the adversary builds. pdqsort used about $2$ and \texttt{std::sort} about $3\,n\log_2 n$. With a partial adversary that controls only a fraction of the values, the maximum was $1.28\,n\log_2 n$ (pdqsort: $1.99$). A hill-climbing search for bad inputs at $n=30{,}000$ found no input above $1.32\,n\log_2 n$. These experiments support, but do not prove, an $O(n\log n)$ worst case.

\section{Experimental evaluation}\label{sec:eval}

\paragraph{Setup.} All languages sorted identical data, generated with splitmix64~\cite{steele2014}, for 11 patterns (Table~\ref{tab:patterns}), 4 element types (int32; double; a 32-byte struct compared by an integer key; strings), and $n\in\{10^3,10^5,10^6\}$ (strings up to $10^5$; Pascal int32 only). For small $n$ up to 64 different arrays were used per measurement, so that the branch predictor cannot learn a single input. The algorithms were run in turn and the best of 5 rounds is reported, in nanoseconds per element. The competitors are pdqsort~\cite{peters2021}, \texttt{std::sort} (libstdc++) and Timsort~\cite{cpptimsort} in C++; \texttt{sort\_unstable} (ipnsort) and \texttt{sort} (driftsort) in Rust; \texttt{slices.Sort} (pdqsort) and \texttt{slices.SortStableFunc} in Go; and the library \texttt{TArrayHelper.Sort} in Free Pascal. Compilers: gcc~13.3 and clang~18.1 with \texttt{-O2 -march=native}; Rust~1.97 with \texttt{target-cpu=native}; Go~1.24; Free Pascal~3.2.2 with \texttt{-O3}. The machine is a 4-core cloud virtual machine (Intel Xeon, 2.3\,GHz), which is noisy: differences below about 10\% should not be read as significant.

\begin{table}[htbp]
\centering\small
\caption{Input patterns ($r$ = a pseudo-random 64-bit value).}\label{tab:patterns}
\begin{tabular}{lll}\toprule
\# & Pattern & Definition of $a_i$\\\midrule
0 & random & $r \bmod 2\cdot10^9$\\
1 & sorted & $i$\\
2 & reversed & $n-i$\\
3 & nearly sorted & $i$, then $n/100+1$ random swaps\\
4 & few distinct & $r \bmod 4$\\
5 & up-then-down & $i$ if $i<n/2$, else $n-i$\\
6 & sorted + random tail & $i$; the last $n/20$ values are $r\bmod n$\\
7 & sorted, big first & $i+1$; $a_0=n+5$\\
8 & 3 runs (up/down/up) & $i$; $n-i$; $i-n/2$ on the three thirds\\
9 & random head + sorted & $r\bmod n$ if $i<n/10$, else $i$\\
10 & reversed, equal keys & $\lfloor (n-i)/4\rfloor$\\\bottomrule
\end{tabular}
\end{table}

\begin{figure}[htbp]
\centering
\includegraphics[width=\linewidth]{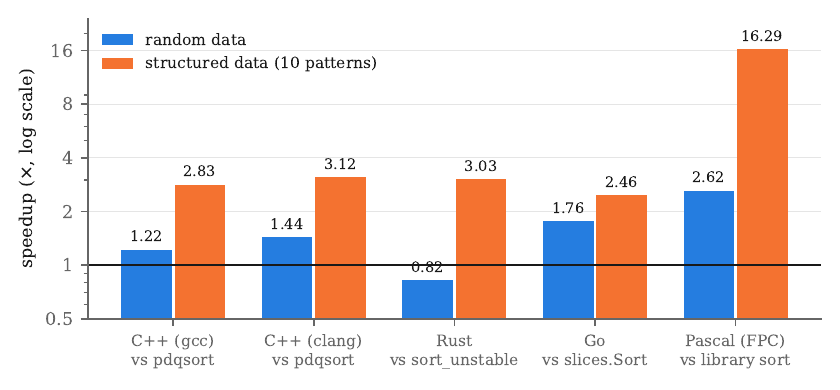}
\caption{Speedup of \Ap{} (final) over each language's standard unstable sort, geometric mean over element types and sizes; ``structured'' = the 10 non-random patterns of Table~\ref{tab:patterns}. Log scale.}\label{fig:speedup}
\end{figure}

\paragraph{Overview.} Figure~\ref{fig:speedup} and Table~\ref{tab:geomean} summarise all results as geometric means of the ratio \emph{competitor time / \Ap{} time} over types and sizes. Ratios above~1 favour \Ap{}.

\begin{table}[htbp]
\centering\footnotesize
\caption{Geometric mean of competitor time / \Ap{} final time. ``Min'' and ``Max'' are over all individual cases. ``\Ap{} final + radix'' is the optional radix path for integers.}\label{tab:geomean}
\resizebox{\linewidth}{!}{\input{tab_geomean.tex}}
\end{table}

\paragraph{Random data.} Table~\ref{tab:random} gives the times at the largest sizes. In C++, \Ap{} is level with pdqsort on numbers with gcc and faster with clang (where the Lomuto partition is enabled), and clearly faster on structs and strings, where pdqsort falls back to a branchy partition. In Go, \texttt{slices.Sort} has no block partition, and \Ap{} is about $1.8\times$ faster. In Rust, ipnsort remains faster on random integers and doubles (by 25--40\%, most at $n=10^3$); on structs and strings the two are level. The remaining gap is not explained by the language: the Rust port of version~5 ran at C++ speed, and the gap is therefore algorithmic.

\begin{table}[htbp]
\centering\small
\caption{Random data, ns per element (lower is better).}\label{tab:random}
\input{tab_random.tex}
\end{table}

\begin{figure}[htbp]
\centering
\includegraphics[width=\linewidth]{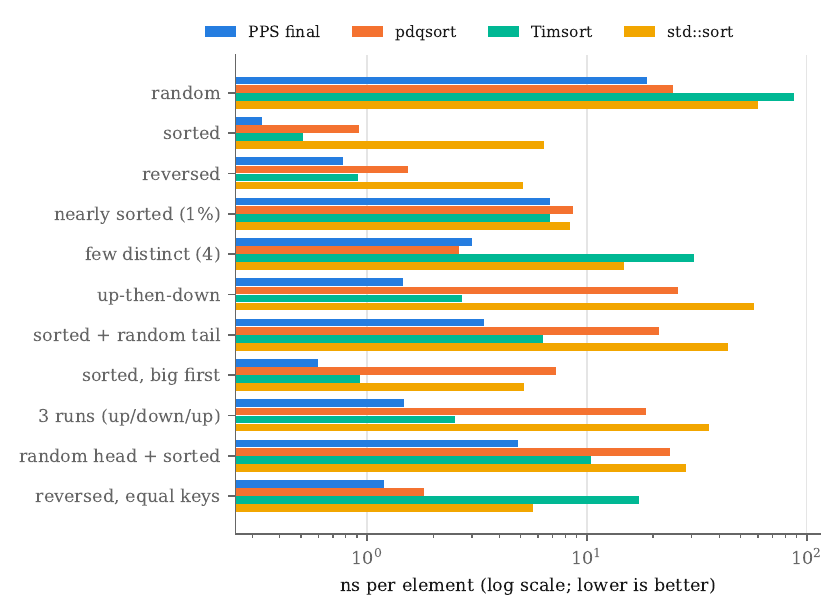}
\caption{C++ (clang), int32, $n=10^6$: time per element for each pattern. Log scale.}\label{fig:patterns}
\end{figure}

\paragraph{Structured data.} Figure~\ref{fig:patterns} and Table~\ref{tab:pat} show all patterns for int32 at $n=10^6$ in C++ (clang). On the patterns made of a few long runs that pdqsort does not detect (up-then-down, three runs, sorted with the largest element first), \Ap{} is 12--18$\times$ faster than pdqsort and 9--40$\times$ faster than \texttt{std::sort}; on fully sorted or reversed input, which pdqsort also recognises, the gain is 2--3$\times$. Against Timsort, which also merges runs, \Ap{} is $1.2$--$1.8\times$ faster on these patterns. The sorted-prefix and trailer pivots matter most for \emph{sorted + random tail} and \emph{random head + sorted}, where pdqsort is $5$--$6\times$ slower. The new handling of non-strict descending runs gives the largest change from version~5 (\emph{reversed, equal keys}: $9.22\to1.19$\,ns). The few-distinct pattern is the only one where \Ap{} final is clearly behind version~5 (3.00 vs 2.35\,ns); there pdqsort is slightly faster too.

\begin{table}[htbp]
\centering\small
\caption{C++ (clang), int32, $n=10^6$, ns per element. Bold: within 3\% of the best.}\label{tab:pat}
\input{tab_patterns.tex}
\end{table}

\paragraph{Pascal.} In Free Pascal \Ap{} is $2.6\times$ faster than the library sort on random data and much faster on structured data, partly because the library's quicksort is quadratic on some of the patterns (the extreme ratio in Table~\ref{tab:geomean} comes from those). The final Pascal version is about 4\% slower than version~5 on random data, within the noise of this machine. It was measured with Free Pascal only, as no Delphi compiler was available.

\section{Discussion and limitations}\label{sec:discussion}

\paragraph{Single machine.} All timings come from one noisy virtual machine with one x86 microarchitecture. Branchless partitions are sensitive to the processor and to the compiler (we found Lomuto slower than the block partition with gcc and therefore enable it only with clang). The results should be reproduced on other x86 and ARM processors before strong claims are made; the benchmark programs and the raw CSV files are part of the release for this purpose.

\paragraph{Same authors, same benchmark.} The patterns were chosen by the developers of the algorithm, and several of them (e.g.\ \emph{sorted + random tail}) are exactly the cases the prefix and trailer pivots were designed for. They are common in practice (appending to a sorted array, or a few updated records), but a benchmark designed independently might weigh them differently.

\paragraph{Where \Ap{} loses.} ipnsort is about $1.2\times$ faster on random integers and doubles in Rust. The nearly-sorted (1\% swaps) pattern became 5--8\% slower than in version~5 (15\% in Rust), the cost of the additional checks. Short interleaved ascending and descending runs (shorter than 32) are not exploited adaptively. The algorithm is not stable.

\paragraph{Theory.} The worst-case bound for the prefix and suffix paths is supported by experiments but not proved (Section~\ref{sec:final}). It would also be interesting to analyse the expected cost of the 2007 algorithm exactly; its pivot is the maximum of a random-length prefix, a distribution that does not seem to have been studied for quicksort.

\section{Conclusion}

A small observation from 2007---use the end of the sorted prefix as the pivot, and tell the next call where that prefix ends---was harmful on its own on several inputs, but once gated by a cheap sample test, mirrored at the end of the range, and combined with run detection and modern branchless partitions, it became part of a general-purpose sort that is competitive with the best unstable sorts on random data and several times faster on structured data. The code in four languages, the test suites and the benchmark data are available at \url{https://github.com/meysam-khadivi/prefix-pivot-sort}; the Rust version is also published on crates.io as \texttt{prefix-pivot-sort}.

\section*{Acknowledgments}
The algorithm of 2007 is the author's own work. Versions 2 to final, the ports to C++, Rust and Go, the test suites, the benchmarks and a first draft of this paper were produced in December 2026 with the help of an AI coding assistant (Claude, by Anthropic), working from the author's original code and under the author's direction. The author has reviewed the results and takes responsibility for the content. The implementations reuse ideas, credited in the source code, from pdqsort (O.~Peters), BlockQuicksort (S.~Edelkamp and A.~Wei{\ss}), ipnsort (L.~Bergdoll and O.~Peters), quadsort (I.~van den Hoven) and Timsort (T.~Peters).

\bibliographystyle{plainnat}
\bibliography{refs}

\end{document}

%% file: tab_geomean.tex
\begin{tabular}{llrrrrr}\toprule
Language & Competitor & All & Random & Structured & Min & Max\\\midrule
C++ (gcc) & PPS final + radix & 0.92 & 0.60 & 0.96 & 0.30 & 1.12\\
 & PPS v5 & 1.19 & 1.05 & 1.21 & 0.73 & 13.15\\
 & pdqsort & 2.62 & 1.22 & 2.83 & 0.79 & 16.95\\
 & std::sort & 5.30 & 1.90 & 5.87 & 1.18 & 40.27\\
 & Timsort & 1.86 & 2.83 & 1.79 & 0.76 & 18.86\\
\midrule
C++ (clang) & PPS final + radix & 0.93 & 0.59 & 0.98 & 0.37 & 1.12\\
 & PPS v5 & 1.21 & 1.23 & 1.21 & 0.79 & 9.96\\
 & pdqsort & 2.91 & 1.44 & 3.12 & 0.87 & 17.80\\
 & std::sort & 5.91 & 2.23 & 6.52 & 1.23 & 39.69\\
 & Timsort & 2.02 & 3.23 & 1.93 & 0.76 & 28.23\\
\midrule
Rust & PPS v5 & 1.21 & 1.26 & 1.21 & 0.72 & 16.04\\
 & sort\_unstable (ipnsort) & 2.69 & 0.82 & 3.03 & 0.69 & 18.04\\
 & sort (driftsort) & 2.03 & 1.15 & 2.15 & 0.74 & 19.83\\
\midrule
Go & PPS final + radix & 0.89 & 0.50 & 0.95 & 0.29 & 1.25\\
 & PPS v5 & 1.14 & 1.06 & 1.15 & 0.58 & 13.36\\
 & slices.Sort (pdqsort) & 2.39 & 1.76 & 2.46 & 0.54 & 11.09\\
 & slices.SortStableFunc & 5.10 & 4.71 & 5.14 & 0.97 & 46.87\\
\midrule
Pascal (FPC) & PPS final + radix & 0.95 & 0.51 & 1.01 & 0.27 & 1.50\\
 & PPS v5 & 1.19 & 0.96 & 1.21 & 0.87 & 11.25\\
 & TArrayHelper.Sort (library) & 13.65 & 2.62 & 16.29 & 2.45 & 4203.35\\
\bottomrule
\end{tabular}

%% file: tab_random.tex
\begin{tabular}{lrrrrr}\toprule
 & \multicolumn{2}{c}{C++ (clang)} & \multicolumn{2}{c}{Rust} & Go\\ \cmidrule(lr){2-3}\cmidrule(lr){4-5}\cmidrule(lr){6-6}
Type ($n$) & PPS & pdqsort & PPS & ipnsort & PPS / \texttt{slices.Sort}\\\midrule
int32 ($10^6$) & 18.9 & 24.6 & 20.2 & 16.1 & 32.1 / 71.2\\
double ($10^6$) & 23.0 & 29.7 & 23.0 & 17.7 & 46.3 / 92.6\\
32-byte struct ($10^6$) & 47.0 & 75.2 & 42.7 & 41.0 & 107.6 / 178.4\\
string ($10^5$) & 126.8 & 184.8 & 89.7 & 92.0 & 119.2 / 160.7\\
\bottomrule
\end{tabular}

%% file: tab_patterns.tex
\begin{tabular}{lrrrrr}\toprule
Pattern & PPS & PPS v5 & pdqsort & \texttt{std::sort} & Timsort\\\midrule
random & \textbf{18.87} & 26.64 & 24.58 & 60.19 & 87.44\\
sorted & \textbf{0.33} & \textbf{0.33} & 0.92 & 6.39 & 0.51\\
reversed & 0.78 & \textbf{0.72} & 1.53 & 5.10 & 0.91\\
nearly sorted (1\%) & \textbf{6.78} & \textbf{6.71} & 8.67 & 8.37 & \textbf{6.81}\\
few distinct (4) & 3.00 & \textbf{2.35} & 2.62 & 14.83 & 30.70\\
up-then-down & 1.46 & \textbf{1.41} & 25.89 & 57.75 & 2.69\\
sorted + random tail & \textbf{3.40} & 3.58 & 21.29 & 43.95 & 6.35\\
sorted, big first & \textbf{0.60} & \textbf{0.60} & 7.23 & 5.17 & 0.93\\
3 runs (up/down/up) & 1.47 & \textbf{1.42} & 18.64 & 36.05 & 2.52\\
random head + sorted & \textbf{4.86} & 5.06 & 23.93 & 28.25 & 10.40\\
reversed, equal keys & \textbf{1.19} & 9.22 & 1.82 & 5.66 & 17.31\\
\bottomrule
\end{tabular}